# Sounding Stage: Developing an Inhabitable Augmented Painting through Embodied Interaction

Luciano Ciamarone
Perceptrum$^2$
valmovigo@musician.org

Dora Motèque
Perceptrum$^2$
hello@perceptrum.net

**Abstract**

Computational painting and embodied interactive environments are often discussed through different research traditions. This paper examines their intersection through *Sounding Stage*, an ongoing development from the *Sounding Canvas* series in which a painting becomes a spatial environment inhabited by a performer.

Through a Research through Design process, we investigate the extension of the *Sounding Canvas* architecture to a distributed arrangement of painted elements. Larger sensing surfaces and longer cable runs exposed limitations in the original capacitive sensing approach, leading to the design and manufacture of a CAP1114-based sensing board that is currently under evaluation. The LSTM-based interaction model developed for *Sounding Canvas* is reused unchanged.

The paper proposes *Inhabitable Augmented Painting* and identifies four emerging principles: painting as environment, embodied inhabitation, relational perception, and performative openness. The contribution is design knowledge from an ongoing technical and artistic process within Perceptrum's research into Augmented Painting, together with a vocabulary for further investigation of computational painting as an embodied physical medium.

## 1 Introduction

*Sounding Stage* is an ongoing design-research project that extends the interactive painting system developed through the *Sounding Canvas* series toward a spatial and performative configuration. *Sounding Canvas* explores painting as a physical artwork capable of sensing touch and producing audiovisual responses through embedded computation[1, 2]. *Sounding Stage* extends this approach across multiple painted elements that occupy vertical and horizontal surfaces and can be physically inhabited by a performer.

The development raises a specific question: how can the sensing and computational architecture of an Augmented Painting be extended when the painting becomes a distributed environment inhabited through bodily movement? This question emerged from practice. The first *Sounding Stage* implementation reused the capacitive sensing architecture developed for *Sounding Canvas*, but larger sensing surfaces and longer connections made reliable detection more difficult. The resulting limitation became a design-research problem because sensing reliability directly affects the performer's interaction with the work.

This paper reports the ongoing development through a Research through Design process [14, 5]. The LSTM-based interaction model developed for *Sounding Canvas* was reused unchanged, while the physical sensing layer is being reconsidered. This separation allows the research to examine the sensing problem independently from the temporal interaction model. The resulting design iteration is a CAP1114-based sensing board, which has been manufactured and is currently being experimentally evaluated.

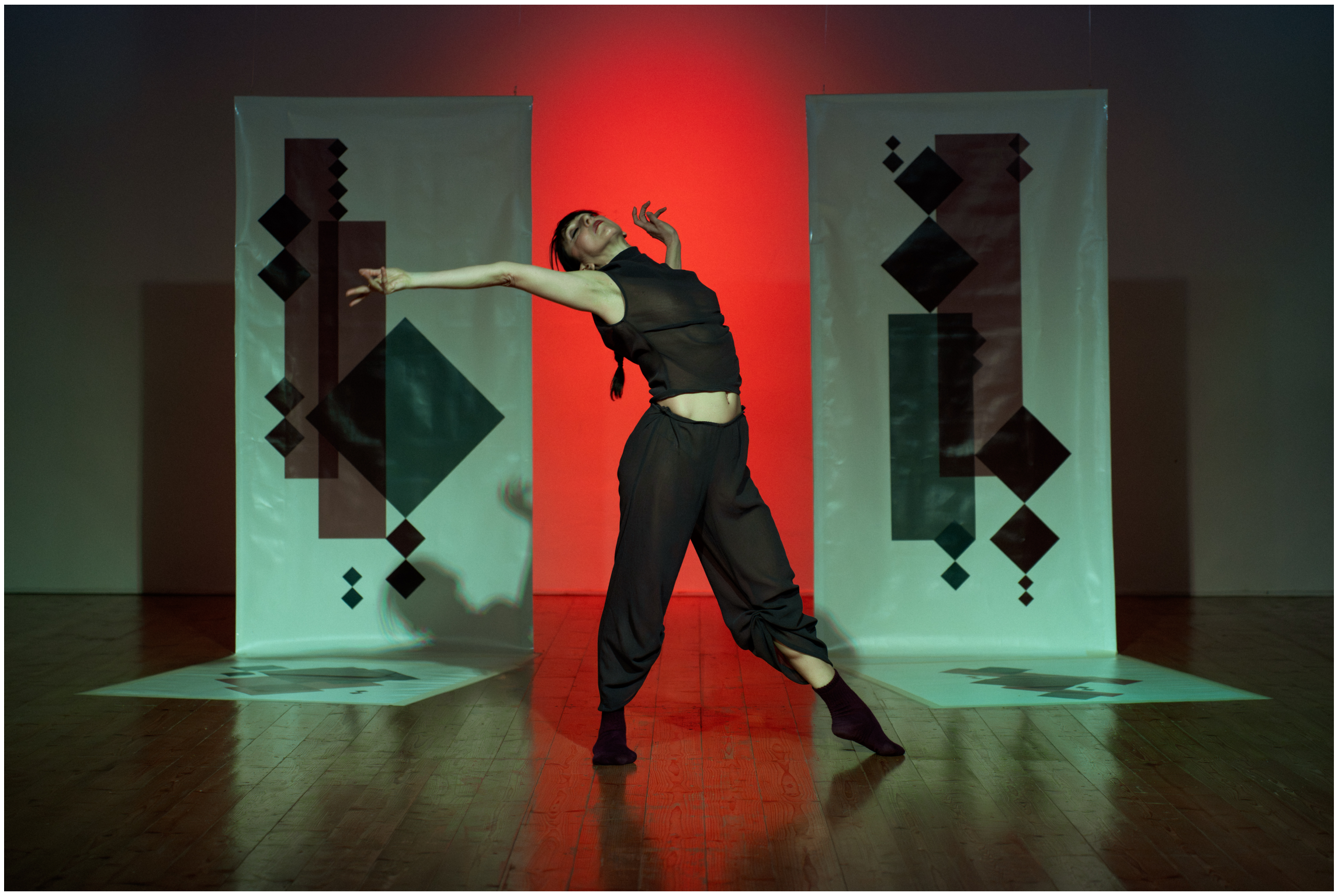

Figure 1: *The Visible Breath of Frequency*, the first work developed within the *Sounding Stage* framework, composed of four painted elements: two vertically suspended paintings and two floor paintings. During performance, the dancer moves between and interacts with the painted surfaces through movement and touch, inhabiting the distributed pictorial composition while contributing to an evolving sonic environment.

The paper first defines our use of *Augmented Painting* and introduces *Inhabitable Augmented Painting*. It then documents the Research through Design process, from the reuse of the *Sounding Canvas* architecture through the scaling problem and the development of the new sensing architecture. The paper next presents the current material configuration and ongoing experiments, followed by four emerging principles derived from the development and performance of the work. The discussion then considers the design knowledge produced through this process and the remaining research questions.

# 2 From Image Processing to Augmented Painting

The term “augmentation” is used across computational art, human-computer interaction, and visual media for processes that add computational information or functionality to an existing representation [8, 11, 9]. In many computational approaches to visual media, augmentation operates on the image or another representation of the artwork: computation can transform, overlay, analyze, or modify the visual signal while the physical support remains unchanged. We use the term at the level of the physical artwork itself.

## 2.1 From the Image to the Physical Artwork

Perceptrum[2] defines an *Augmented Painting* as a physical painting whose material configuration incorporates sensing, computation, and, where applicable, actuation as part of its expressive system [10]. The painting remains the primary artistic object while its physical structure becomes part of the computational system.

This identifies a different locus of computational intervention. In image-based augmentation, computation primarily operates on a representation of the artwork. In an Augmented Painting, sensing and computation are materially integrated into the artwork and extend how it can be touched, perceived, heard, or otherwise experienced [7, 6]. The sensing elements, electronic components, and computational processes therefore form part of the material system of the work.

This definition provides the basis for the *Sounding Canvas* series. The project begins with painting as a physical and pictorial object and integrates sensing and computation into that object, allowing physical contact to participate in the generation and organization of audiovisual responses.

## 2.2 An Ontology of Augmented Physical Objects

Perceptrum$^2$ situates Augmented Painting within a broader class of *Augmented Physical Objects*: physical objects whose identity and defining material characteristics are retained while embedded sensing, computation, and/or actuation extend their expressive or interactive possibilities [13]. The ontology distinguishes artistic forms according to the identity of the augmented object:

```
Augmented Physical Object
|
+-- Augmented Painting
|   |
|   +-- Inhabitable Augmented Painting
|
+-- Augmented Musical Instrument
```

An *Augmented Painting* is therefore an Augmented Physical Object whose primary identity is that of a painting. Its augmentation does not require the painting to become an image, display, or conventional interface. The physical painting remains the artistic composition while its computational system extends its interactive and audiovisual capabilities.

## 2.3 From Augmented Painting to Inhabitable Augmented Painting

*Sounding Stage* extends this configuration by changing the spatial and embodied conditions of the artwork. In *Sounding Canvas*, the augmented painting is organized around a localized physical surface. In *Sounding Stage*, the painted composition is distributed across multiple vertical and horizontal elements that occupy different positions in space and can be entered and traversed by a performer.

We use *Inhabitable Augmented Painting* to describe an Augmented Painting whose physical and computational configuration forms a spatial environment that can be inhabited through bodily movement [4, 12]. In this sense, three conditions characterize the configuration: the painting remains the primary artistic medium, its composition extends across spatially distributed physical elements, and bodily movement and contact within those elements form part of the work's computational behavior.

# 3 Research through Design: Scaling the Augmented Painting

The development of *Sounding Stage* followed a Research through Design process in which material, technical, and artistic requirements were investigated through successive implementation decisions. The process began by extending components of *Sounding Canvas* and observing where they ceased to satisfy the new spatial configuration.

### 3.1 Reusing the Sounding Canvas Architecture

The first design decision was to reuse the sensing and interaction architecture developed for *Sounding Canvas*. The initial *Sounding Stage* implementation therefore employed the same capacitive sensing approach, based on an Arduino Uno and the `CapacitiveSensor` library. Conductive sensing areas were positioned behind the painted surfaces so that physical contact could be detected without introducing conventional interface elements onto the visible artwork.

The LSTM-based interaction model developed for *Sounding Canvas* was also reused unchanged [3]. In the original system, the model integrates interaction over time and contributes to the interpretation of successive sensor events. Keeping the same model established continuity between the two works while allowing the new development to focus on the physical sensing architecture.

### 3.2 Encountering the Scaling Problem

The first work developed within the *Sounding Stage* framework was *The Visible Breath of Frequency*, presented in April 2026. It consisted of four painted elements: two vertically suspended curtains and two painted floor surfaces (Figure 1). These elements formed a single composition distributed across the performance space, requiring the performer to move between surfaces and interact with them through different parts of the body.

The initial implementation reused the capacitive sensing architecture developed for *Sounding Canvas*. However, the physical conditions had changed substantially. The earlier system was developed for localized painted surfaces with relatively short connections between sensing elements and electronics. *Sounding Stage* introduced larger sensing areas, longer cable runs, and sensing across vertical and horizontal elements distributed through the space. When more than two sensing channels were connected, the sensor signal became indistinguishable from the background noise. Physical contact therefore no longer produced a clearly detectable change in the measured delta capacitance, making reliable touch detection impossible. This exposed a limitation of the sensing architecture when extended to the larger and spatially distributed configuration of *Sounding Stage*.

This limitation became the next Research through Design problem. Since the sensing system must distinguish physical contact across multiple painted elements, the sensing architecture had to be reconsidered.

### 3.3 Designing and Evaluating an Alternative Sensing Architecture

The scaling problem led to the design and manufacture of a new sensing board based on the CAP1114 capacitive touch controller. The board provides dedicated capacitive sensing channels within the Arduino-based architecture and is intended to investigate whether this configuration can better support the larger sensing areas and distributed physical arrangement of Sounding Stage.

## 4 Current State and Ongoing Experiments

The current material configuration consists of the painted elements, embedded conductive sensing areas, and the custom CAP1114-based sensing board. The ongoing experiments are performed directly on the material components of the work, allowing the new sensing architecture to be evaluated within the physical and spatial conditions of the installation.

### 4.1 Configuration and Computational Continuity

The new sensing architecture replaces the software-based RC timing approach used in *Sounding Canvas* with a dedicated CAP1114 capacitive touch controller. The custom Arduino shield provides 14 independent sensing channels, together with hardware-level baseline calibration and digital filtering. These features are being investigated in relation to the larger sensing areas, longer cable runs, and environmental noise encountered in the distributed configuration (Figure 2).

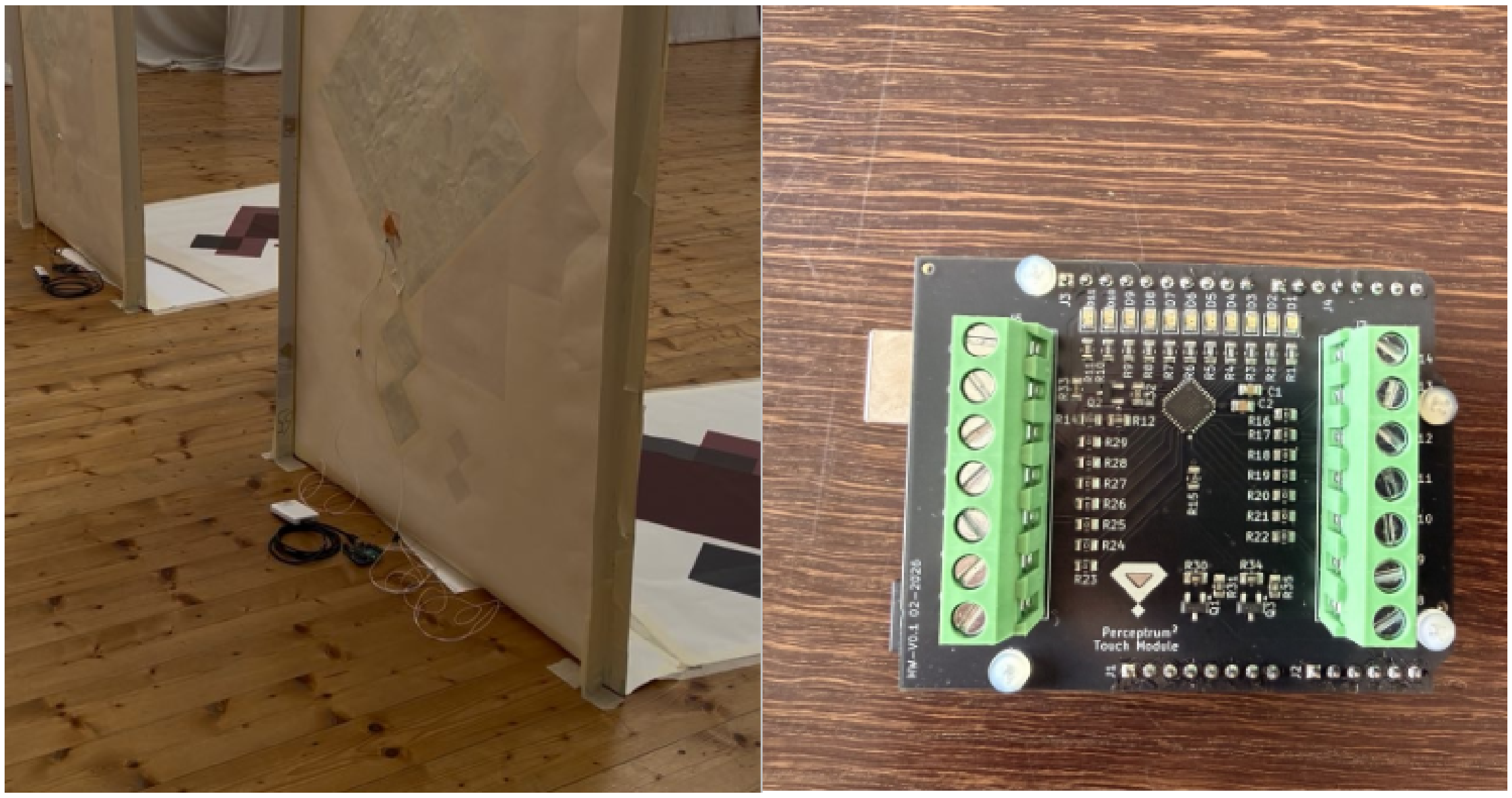

Figure 2: Rear of the painted curtains with conductive foil electrodes and the custom sensing board based on the CAP1114 capacitive touch controller.

The computational layer maintains continuity with *Sounding Canvas*. Its LSTM-based interaction model processes sequences combining sound identity, timing, touch duration, gesture speed, and sensor channel to predict subsequent interaction [3].

## 4.2 Ongoing Sensing Experiments

The CAP1114 board has been manufactured and is currently being evaluated through experiments on the painted components of *Sounding Stage*. The experiments examine contact-detection stability across the sensing areas and cable configurations required by the work, with particular attention to sensor placement, cable routing, and consistency across different channels.

The evaluation also examines how the hardware-detected interaction is represented in the data received by the existing software system, including the spatial identity of the sensing channel. The CAP1114 architecture is still under evaluation and its suitability for the final configuration has not yet been established. The results will inform the integration of multiple sensing elements across the vertical and horizontal painted components and their representation within the existing interaction system.

# 5 Inhabitable Augmented Painting: Emerging Principles

The development described above suggests four emerging principles that currently characterize *Inhabitable Augmented Painting*: painting as environment, embodied inhabitation, relational perception, and performative openness. These principles derive from the spatial configuration of *The Visible Breath of Frequency*, the ongoing sensing experiments, and observations from its performance context. They constitute provisional design knowledge produced through the Research through Design process, not a completed theoretical framework.

## 5.1 Painting as Environment

In *Sounding Stage*, painted elements are distributed across vertical and horizontal surfaces, forming a composition that the performer can enter and move through. The spatial relationships between the elements therefore become part of the work. Anna Manes described the experience as “dancing with the environment rather than simply inside it”, indicating that the painted configuration is experienced as part of the performance space itself.

## 5.2 Embodied Inhabitation

The performer interacts with the distributed composition through movement and physical contact. Different parts of the body can engage with different painted elements, such as a hand contacting a suspended surface or a foot contacting a floor region (Figure 3). Movement between the elements consequently becomes part of the interaction, positioning the performer within the pictorial composition rather than in front of a single painted surface.

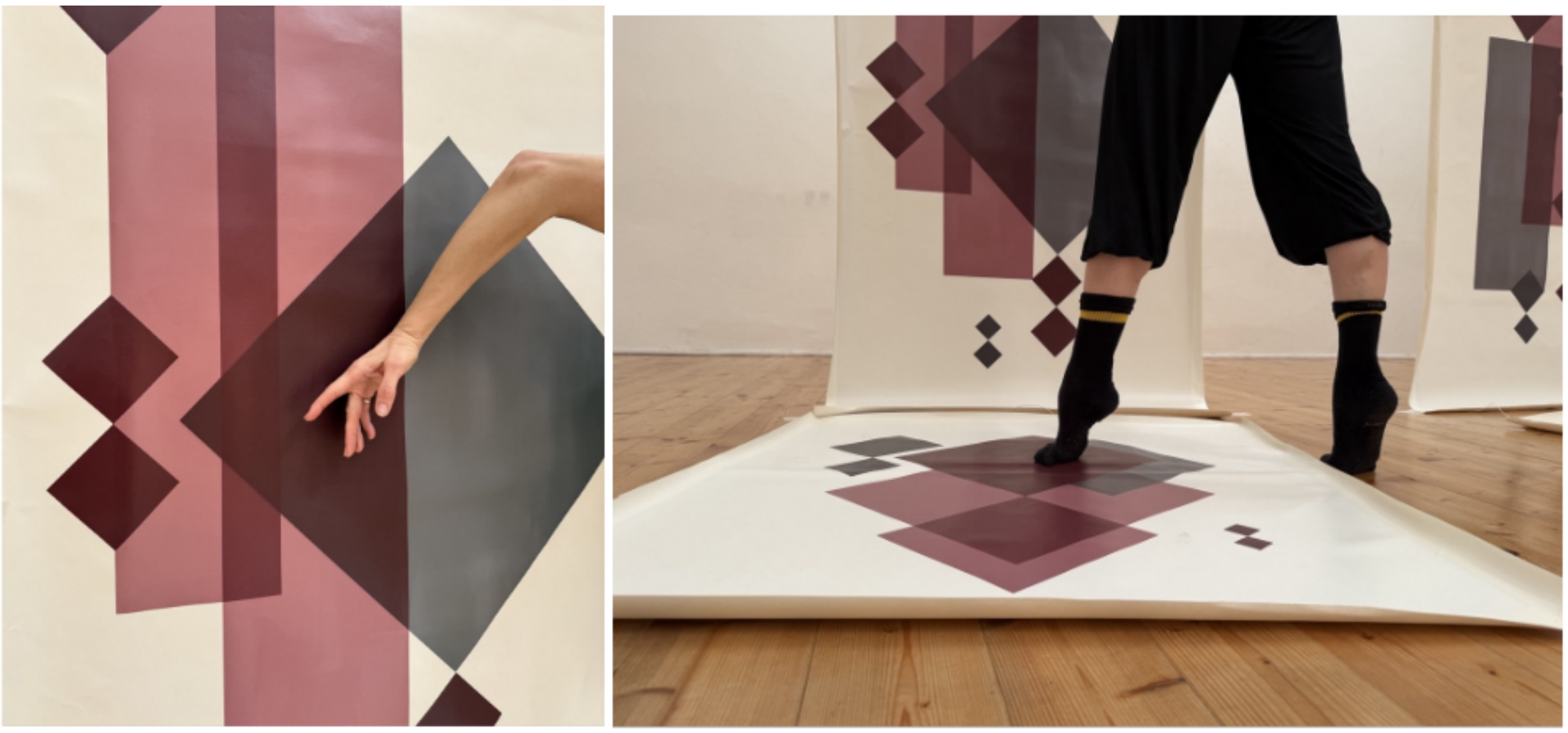

Figure 3: Two forms of embodied interaction in *Sounding Stage*. Left: hand contact with a painted curtain. Right: foot contact with a painted floor region.

## 5.3 Relational Perception

The interaction is experienced through relationships among bodily movement, painted elements, spatial position, sensor events, and sound. The existing LSTM model interprets sequences of interaction, while the sensing channel identifies the spatial location of each event. Interaction is therefore not reduced to isolated input-response pairs but unfolds through the temporal and spatial relationships established between body, painting, and sound.

## 5.4 Performative Openness

Anna Manes also described the work as an “open artwork” whose behavior “never behaves exactly the same way twice”. The interaction model contributes to this openness by interpreting sequences of interaction instead of assigning every contact to a fixed audiovisual response. The performer can therefore vary movements, contacts, and their temporal organization while remaining within the material and computational conditions of the work.

Together, these principles summarize the current design knowledge of *Sounding Stage*: the painting establishes an environment, the performer inhabits its spatial composition, interaction is perceived through relationships among its elements, and the resulting performance remains open to variation.

## 6 Discussion

The development of *Sounding Stage* shows that extending an Augmented Painting into a spatial and performative configuration affects both its conceptual and technical conditions. The painted elements form a distributed pictorial composition in which the performer can move and interact, establishing the basis for the notion of Inhabitable Augmented Painting.

The Research through Design process also showed that the sensing architecture cannot be considered independently of the physical scale of the artwork. The capacitive approach developed for *Sounding Canvas* exposed limitations when larger surfaces and longer connections were introduced. The resulting CAP1114 board represents an ongoing technical response, while the unchanged LSTM provides a stable computational reference for its evaluation.

The four emerging principles provide a provisional vocabulary for describing the resulting configuration: painting as environment, embodied inhabitation, relational perception, and performative openness. They connect the physical properties of the painting to the performer's experience without claiming a completed framework.

The main unresolved question is whether the new sensing architecture can provide sufficient reliability for the larger spatial composition. Further iterations will therefore determine how sensing, spatial organization, and performance can be integrated while preserving the painting as the primary artistic medium.

## 7 Conclusion

This paper presented the ongoing development of *Sounding Stage* as an extension of the localized interactive painting developed through *Sounding Canvas*. The Research through Design process exposed a scaling problem in the original sensing architecture and led to the manufacture and ongoing evaluation of a CAP1114-based sensing board, while the existing LSTM model was reused unchanged.

The work proposes *Inhabitable Augmented Painting* as a working concept for describing a physically distributed painting that can be inhabited through bodily movement. The four emerging principles and the current material configuration provide a basis for continuing the investigation.